\documentclass[10pt,conference]{IEEEtran}
\IEEEoverridecommandlockouts
\usepackage{cite}
\usepackage{url}
\usepackage{amsmath,amssymb,amsfonts}
\usepackage{graphicx}
\usepackage{array}
\usepackage{multirow}
\usepackage{makecell}
\usepackage{textcomp}
\usepackage[table]{xcolor}
\usepackage{booktabs}
\usepackage{enumitem}
\usepackage{xspace}
\xspaceaddexceptions{\% ] )}

\usepackage[hidelinks]{hyperref}


\newcommand{\ActAcc}{0.958\xspace}
\newcommand{\ActAccHi}{0.989\xspace}
\newcommand{\ActAccLo}{0.913\xspace}
\newcommand{\ActEdit}{12.3\xspace}
\newcommand{\ActExplore}{71.8\xspace}
\newcommand{\ActKeywordNeg}{60\xspace}
\newcommand{\ActPerClass}{40\xspace}
\newcommand{\ActSample}{260\xspace}
\newcommand{\ActTui}{1.1\xspace}
\newcommand{\ActValidate}{14.3\xspace}

\newcommand{\BestPassThree}{48.2\xspace}
\newcommand{\BestRate}{39.4\xspace}

\newcommand{\BinFiveExplore}{49.2\xspace}
\newcommand{\BinFiveTui}{1.9\xspace}
\newcommand{\BinFiveValidate}{27.7\xspace}
\newcommand{\BinOneExplore}{94.3\xspace}

\newcommand{\CaseDeckFive}{3\xspace}

\newcommand{\CaseGemini}{17\xspace}
\newcommand{\CaseJjui}{0\xspace}
\newcommand{\CaseJjuiCjk}{5\xspace}

\newcommand{\CasePlan}{0\xspace}
\newcommand{\CellInterIS}{45.4\xspace}

\newcommand{\CellInterRL}{25.0\xspace}
\newcommand{\CellInterTS}{15.3\xspace}

\newcommand{\CostMsDs}{0.05\xspace}

\newcommand{\CostOhGp}{2.80\xspace}

\newcommand{\FmAnyReproUn}{70.8\xspace}

\newcommand{\FmExpCorrectRe}{95.8\xspace}
\newcommand{\FmExpCorrectUn}{15.6\xspace}
\newcommand{\FmExpPartialRe}{4.2\xspace}
\newcommand{\FmExpPartialUn}{61.5\xspace}

\newcommand{\FmGLocate}{34.4\xspace}

\newcommand{\FmInstances}{93\xspace}

\newcommand{\FmLocIS}{14\xspace}
\newcommand{\FmLocN}{33\xspace}
\newcommand{\FmLocRL}{18\xspace}

\newcommand{\FmPFaultLocalizationFailure}{13.5\xspace}

\newcommand{\FmPRepairMechanismFailure}{20.8\xspace}

\newcommand{\FmReproNoneRe}{37.5\xspace}
\newcommand{\FmReproNoneUn}{29.2\xspace}

\newcommand{\FmReproRenderRe}{8.3\xspace}
\newcommand{\FmReproRenderUn}{16.7\xspace}
\newcommand{\FmReproTermRe}{4.2\xspace}
\newcommand{\FmReproTermUn}{5.2\xspace}
\newcommand{\FmResolved}{24\xspace}
\newcommand{\FmSpecYesN}{71\xspace}
\newcommand{\FmSpecYesNotCorrect}{80.3\xspace}

\newcommand{\FmTotal}{120\xspace}

\newcommand{\FmValNoneRe}{0.0\xspace}
\newcommand{\FmValNoneUn}{16.7\xspace}

\newcommand{\KappaHiRootLeaf}{0.938\xspace}

\newcommand{\KappaHiSymLeaf}{0.958\xspace}

\newcommand{\KappaLoRootLeaf}{0.769\xspace}

\newcommand{\KappaLoSymLeaf}{0.818\xspace}
\newcommand{\KappaRootDom}{0.875\xspace}
\newcommand{\KappaRootLeaf}{0.861\xspace}

\newcommand{\KappaSymDom}{0.947\xspace}
\newcommand{\KappaSymLeaf}{0.890\xspace}
\newcommand{\LeafCorruptEsc}{4\xspace}
\newcommand{\LeafCrashProj}{7\xspace}
\newcommand{\LeafCrashRoots}{6\xspace}
\newcommand{\LeafFlickerSync}{4\xspace}
\newcommand{\LeafIncorrectState}{6\xspace}
\newcommand{\LeafInputEvent}{9\xspace}

\newcommand{\LeafLayoutProj}{5\xspace}

\newcommand{\LeafNavRoots}{4\xspace}

\newcommand{\LeafPerfSync}{4\xspace}

\newcommand{\LimitMsMax}{17.6\xspace}

\newcommand{\LimitOhMax}{60.9\xspace}
\newcommand{\LimitOhMin}{7.9\xspace}

\newcommand{\MatInterIS}{18\xspace}
\newcommand{\MatProcRL}{13\xspace}
\newcommand{\MatRenderOther}{16\xspace}
\newcommand{\MatRenderRL}{26\xspace}
\newcommand{\MatStateIS}{16\xspace}
\newcommand{\MaxRateNoBoth}{42.4\xspace}

\newcommand{\MaxSd}{4.2\xspace}

\newcommand{\MedianPtwoP}{2,747\xspace}

\newcommand{\NAdjudicated}{18\xspace}
\newcommand{\NAiInst}{58\xspace}
\newcommand{\NAiNoReasonix}{19\xspace}
\newcommand{\NAllEight}{23\xspace}

\newcommand{\NAttempts}{2,640\xspace}

\newcommand{\NCandRepos}{89\xspace}

\newcommand{\NCfgAiLower}{8\xspace}
\newcommand{\NCoarse}{20,113\xspace}

\newcommand{\NCurated}{723\xspace}

\newcommand{\NDev}{30\xspace}
\newcommand{\NEffortHigher}{8\xspace}
\newcommand{\NExt}{193\xspace}

\newcommand{\NExtNeovim}{157\xspace}
\newcommand{\NFine}{1,526\xspace}

\newcommand{\NFtwoPTests}{359\xspace}

\newcommand{\NHarness}{89\xspace}
\newcommand{\NHeldout}{80\xspace}
\newcommand{\NInstances}{110\xspace}

\newcommand{\NNever}{41\xspace}
\newcommand{\NNoFtwoP}{224\xspace}
\newcommand{\NOtherInst}{52\xspace}
\newcommand{\NOtherNoNeovim}{29\xspace}
\newcommand{\NPRs}{30,762\xspace}

\newcommand{\NPackaged}{644\xspace}

\newcommand{\NPairSig}{8\xspace}

\newcommand{\NPairTests}{28\xspace}

\newcommand{\NPairs}{695\xspace}
\newcommand{\NPilotNone}{78\xspace}

\newcommand{\NRepos}{11\xspace}

\newcommand{\NRetained}{303\xspace}

\newcommand{\NShellCommands}{180,648\xspace}
\newcommand{\NSomeConfigs}{46\xspace}

\newcommand{\NValidated}{331\xspace}
\newcommand{\NWithTui}{290\xspace}
\newcommand{\NvimShareAll}{59.4\xspace}

\newcommand{\OraAnyInst}{79\xspace}
\newcommand{\OraAnyInstPct}{71.8\xspace}

\newcommand{\OraKeyEventReplayInst}{33\xspace}

\newcommand{\OraMechEmu}{23\xspace}
\newcommand{\OraMechEvent}{54\xspace}
\newcommand{\OraMechPty}{2\xspace}
\newcommand{\OraMechRender}{59\xspace}
\newcommand{\OraNoUiInst}{31\xspace}
\newcommand{\OraNoUiReasonix}{19\xspace}
\newcommand{\OraNoUiStateDisplay}{17\xspace}

\newcommand{\OraScreenRenderAssertInst}{42\xspace}

\newcommand{\OraTerminalEnvInst}{5\xspace}

\newcommand{\OraTerminalSizeInst}{29\xspace}

\newcommand{\PNever}{37.3\xspace}
\newcommand{\PPtwoPRejected}{9.5\xspace}

\newcommand{\PooledRate}{32.7\xspace}
\newcommand{\RateAi}{22.1\xspace}
\newcommand{\RateAiNoReasonix}{20.4\xspace}

\newcommand{\RateNoBoth}{35.4\xspace}

\newcommand{\RateNoUiOracle}{26.7\xspace}

\newcommand{\RateOther}{44.4\xspace}
\newcommand{\RateOtherNoNeovim}{45.3\xspace}
\newcommand{\RateUiOracle}{35.0\xspace}
\newcommand{\RateWithTui}{25.2\xspace}
\newcommand{\RateWithoutTui}{33.6\xspace}
\newcommand{\RepoMacro}{29.5\xspace}
\newcommand{\RepoMaxName}{lazygit\xspace}
\newcommand{\RepoMaxRate}{69.8\xspace}
\newcommand{\RepoMinName}{codex\xspace}
\newcommand{\RepoMinRate}{0.0\xspace}

\newcommand{\RepoRateNeovim}{43.3\xspace}
\newcommand{\RepoRateReasonix}{23.0\xspace}

\newcommand{\SelChi}{5.13\xspace}
\newcommand{\SelInterBench}{24.5\xspace}
\newcommand{\SelInterExcl}{35.3\xspace}
\newcommand{\SelP}{0.162\xspace}
\newcommand{\SelRenderBench}{38.2\xspace}
\newcommand{\SelRenderExcl}{37.5\xspace}

\newcommand{\SpecExpNotYesNeovim}{21.7\xspace}
\newcommand{\SpecExpNotYesReasonix}{6.8\xspace}
\newcommand{\SpecExpYesNeovim}{49.3\xspace}
\newcommand{\SpecExpYesReasonix}{29.3\xspace}

\newcommand{\TopThreeShare}{69.1\xspace}
\newcommand{\TrajTuiAll}{11.0\xspace}

\newcommand{\UnionRunMax}{63\xspace}
\newcommand{\UnionRunMin}{59\xspace}
\newcommand{\WithinFiftyMsMin}{86.9\xspace}
\newcommand{\WithinNinetyMin}{82.0\xspace}

\newcommand{\WorstRate}{20.3\xspace}

\newcommand{\nRootDomInteractionStateFaults}{48\xspace}
\newcommand{\nRootDomProtocolEncodingFaults}{14\xspace}
\newcommand{\nRootDomRenderingLayoutFaults}{43\xspace}
\newcommand{\nRootDomTerminalSessionFaults}{5\xspace}

\newcommand{\nRootScreenSynchronizationFault}{15\xspace}

\newcommand{\nRootUnicodeTextHandlingFault}{5\xspace}

\newcommand{\nSymDomInteractionFailures}{27\xspace}
\newcommand{\nSymDomProcessFailures}{24\xspace}
\newcommand{\nSymDomRenderingFailures}{42\xspace}
\newcommand{\nSymDomStateDisplayFailures}{17\xspace}

\newcommand{\nSymIncorrectDisplayedValue}{7\xspace}
\newcommand{\nSymInputFailure}{13\xspace}

\newcommand{\nSymLayoutError}{13\xspace}

\newcommand{\nSymNavigationFailure}{6\xspace}
\newcommand{\nSymOutdatedDisplay}{10\xspace}
\newcommand{\nSymPerformanceDegradation}{5\xspace}
\newcommand{\nSymRedrawFlicker}{5\xspace}
\newcommand{\nSymScreenCorruption}{5\xspace}
\newcommand{\nSymSessionCrash}{15\xspace}

\newcommand{\nxRootDomInteractionStateFaults}{23\xspace}
\newcommand{\nxRootDomProtocolEncodingFaults}{7\xspace}
\newcommand{\nxRootDomRenderingLayoutFaults}{15\xspace}
\newcommand{\nxRootDomTerminalSessionFaults}{3\xspace}

\newcommand{\nxRootScreenSynchronizationFault}{5\xspace}

\newcommand{\nxSymDomInteractionFailures}{15\xspace}
\newcommand{\nxSymDomProcessFailures}{13\xspace}
\newcommand{\nxSymDomRenderingFailures}{15\xspace}
\newcommand{\nxSymDomStateDisplayFailures}{5\xspace}

\newcommand{\pRootDomInteractionStateFaults}{43.6\xspace}
\newcommand{\pRootDomProtocolEncodingFaults}{12.7\xspace}
\newcommand{\pRootDomRenderingLayoutFaults}{39.1\xspace}
\newcommand{\pRootDomTerminalSessionFaults}{4.5\xspace}

\newcommand{\pSymDomInteractionFailures}{24.5\xspace}
\newcommand{\pSymDomProcessFailures}{21.8\xspace}
\newcommand{\pSymDomRenderingFailures}{38.2\xspace}
\newcommand{\pSymDomStateDisplayFailures}{15.5\xspace}

\newcommand{\rRootDomInteractionStateFaults}{34.3\xspace}
\newcommand{\rRootDomProtocolEncodingFaults}{41.7\xspace}
\newcommand{\rRootDomRenderingLayoutFaults}{29.0\xspace}
\newcommand{\rRootDomTerminalSessionFaults}{23.3\xspace}

\newcommand{\rRootEventActionFault}{47.2\xspace}

\newcommand{\rRootScreenSynchronizationFault}{13.9\xspace}

\newcommand{\rRootUnicodeTextHandlingFault}{60.0\xspace}

\newcommand{\rSymDomInteractionFailures}{43.4\xspace}
\newcommand{\rSymDomProcessFailures}{31.4\xspace}
\newcommand{\rSymDomRenderingFailures}{31.6\xspace}
\newcommand{\rSymDomStateDisplayFailures}{19.9\xspace}

\newcommand{\rSymInputFailure}{68.3\xspace}

\newcommand{\rSymPerformanceDegradation}{2.5\xspace}
\newcommand{\rSymRedrawFlicker}{4.2\xspace}

\newcommand{\rmRootDomInteractionStateFaults}{45.0\xspace}
\newcommand{\rmRootDomProtocolEncodingFaults}{52.2\xspace}
\newcommand{\rmRootDomRenderingLayoutFaults}{17.7\xspace}
\newcommand{\rmRootDomTerminalSessionFaults}{19.4\xspace}

\newcommand{\rmSymDomInteractionFailures}{46.8\xspace}
\newcommand{\rmSymDomProcessFailures}{32.4\xspace}
\newcommand{\rmSymDomRenderingFailures}{20.2\xspace}
\newcommand{\rmSymDomStateDisplayFailures}{33.1\xspace}

\newcommand{\rxRootDomInteractionStateFaults}{43.7\xspace}
\newcommand{\rxRootDomProtocolEncodingFaults}{44.0\xspace}
\newcommand{\rxRootDomRenderingLayoutFaults}{18.1\xspace}
\newcommand{\rxRootDomTerminalSessionFaults}{38.9\xspace}

\newcommand{\rxRootScreenSynchronizationFault}{0.8\xspace}

\newcommand{\rxSymDomInteractionFailures}{40.0\xspace}
\newcommand{\rxSymDomProcessFailures}{45.5\xspace}
\newcommand{\rxSymDomRenderingFailures}{21.7\xspace}
\newcommand{\rxSymDomStateDisplayFailures}{36.7\xspace}

\newcommand{\rqfinding}[2]{%
\par\smallskip
\noindent\begingroup
\setlength{\fboxsep}{4pt}%
\fcolorbox{black!20}{gray!8}{%
\begin{minipage}{\dimexpr\linewidth-2\fboxsep-2\fboxrule\relax}
\textbf{Finding #1.} #2
\end{minipage}}%
\endgroup
\par\smallskip
}
\def\BibTeX{{\rm B\kern-.05em{\sc i\kern-.025em b}\kern-.08em
    T\kern-.1667em\lower.7ex\hbox{E}\kern-.125emX}}

\hypersetup{
  pdftitle={TUIBench: A Reproducible Benchmark for Textual User Interface Issue Resolution},
  pdfauthor={Fulun Ye, Jiongchi Yu, Kai Huang, Xiao Peng, Haoran Wang, Zhaoxuan Li, Zhipeng Liu, Ziming Zhao},
  pdfkeywords={Textual User Interfaces, Automated Program Repair, Benchmark, LLM Agents}
}

\begin{document}

\title{TUIBench: A Reproducible Benchmark for Textual User Interface Issue Resolution}

\author{
\IEEEauthorblockN{
Fulun Ye\textsuperscript{1,*},
Jiongchi Yu\textsuperscript{2,*},
Kai Huang\textsuperscript{3,\dag},
Xiao Peng\textsuperscript{1},\\
Haoran Wang\textsuperscript{4},
Zhaoxuan Li\textsuperscript{5,6},
Zhipeng Liu\textsuperscript{1},
and Ziming Zhao\textsuperscript{1,\dag}}
\IEEEauthorblockA{
\textsuperscript{1}\textit{Zhejiang University}, Hangzhou, China \qquad
\textsuperscript{2}\textit{Nanyang Technological University}, Singapore\\
\textsuperscript{3}\textit{Technical University of Munich}, Heilbronn, Germany \qquad
\textsuperscript{4}\textit{Northwestern Polytechnical University}, Xi'an, China\\
\textsuperscript{5}\textit{Institute of Information Engineering, Chinese Academy of Sciences}, Beijing, China\\
\textsuperscript{6}\textit{School of Cyber Security, University of Chinese Academy of Sciences}, Beijing, China}
\IEEEauthorblockA{
\{ashenye, pengx, zhipengliu, zhaoziming\}@zju.edu.cn \;\textperiodcentered\;
jiongchiyu@acm.org\\
kai-kevin.huang@tum.de \;\textperiodcentered\;
haoran\_wang\_@mail.nwpu.edu.cn \;\textperiodcentered\;
lizhaoxuan@iie.ac.cn}
\thanks{\textsuperscript{*}Equal contribution. \textsuperscript{\dag}Corresponding authors.}
}

\maketitle

\begin{abstract}
Textual user interfaces (TUIs) have become an increasingly important interaction layer in modern developer workflows, especially as large language model (LLM)-based coding agents operate through terminal-native interfaces.
Yet TUI reliability remains underexplored.
Unlike conventional command-line interfaces (CLIs) and graphical user interfaces (GUIs), TUIs are governed by terminal-mediated interaction state, including rendering behavior and session context.
Their output and control share one byte stream that the terminal renders as a cell grid, so observing a TUI failure requires replaying input and inspecting or emulating the full rendered terminal screen grid.

To bridge this gap, we present TUIBench, a reproducible benchmark for understanding and evaluating real-world TUI issue resolution.
TUIBench contains 110 validated issue-resolution instances collected from real TUI bug reports across 11 actively maintained, test-backed open-source TUI projects, each paired with its developer fix and hidden verifier tests.
Based on TUIBench, we conduct an empirical characterization of TUI bugs and derive a taxonomy covering 15 user-observable symptoms and 10 underlying root causes, which two independent coders applied consistently with high inter-rater agreement.

We run eight model--scaffold configurations three times each.
The best configuration resolves only \BestRate\% of the instances on average, and \NNever instances are never resolved.
Agents rarely run the TUI in a terminal, and many failed repairs address the symptom rather than the fault.
TUIBench's verifiers check the UI model and the rendered frame rather than a live terminal.
These results position TUIBench as a benchmark for developing repair techniques and verifiers that account for terminal-mediated interaction and full screen-level rendering behavior.

\end{abstract}


\section{Introduction}
\label{sec:intro}

Textual user interfaces (TUIs) have become an increasingly important interaction layer in modern developer workflows, including developer tools, infrastructure utilities, terminal/session managers, system monitors, and LLM-based coding agents.
Unlike command-scoped CLIs, TUIs maintain persistent interactive screens inside a terminal.

This stateful interaction model makes TUI reliability a distinct software-engineering concern.
A TUI issue manifests through terminal-rendered interactive behavior, such as rendering, layout, viewport state, cursor position, focus, input handling, terminal protocols, text semantics, or session-dependent execution.
CLI issues are usually observed through command outputs and exit status, while GUI issues are studied through graphical widgets and event systems.
A TUI writes text and control sequences into the same byte stream, and a terminal emulator turns that stream into a grid of character cells.
A bug can therefore be invisible in the application's strings yet visible on the grid, as when a captured erase sequence repaints the background beyond a pane border~\cite{agent_deck_issue_579}.
What sets TUI issues apart is how they are observed and reproduced, not that they are harder to fix.
Because there is no widget tree to query, reproducing such a bug requires replaying input and inspecting or emulating the terminal screen (Section~\ref{sec:tui-vs-gui-cli}).

Existing work motivates but does not fully address TUI reliability as a distinct target.
Prior studies show that interface behavior can cause observable failures and provide taxonomies for software faults and repairs \cite{gui_defects,gui_characterization,bugs_in_pods,agentic_ai_faults}.
Work on command-line environments, interactive coding, and terminal agents further highlights the terminal as an important medium for execution, feedback, and collaboration \cite{cli_customization,intercode,terminal_bench,longcli_bench,terminal_is_all_you_need}.
Meanwhile, software-engineering agents and SWE-bench-style benchmarks offer models for evaluating real repository repairs \cite{swe_agent,openhands,autocoderover,swe_bench,multi_swe_bench,swe_bench_pro}.
These lines of work, however, repair or operate on other kinds of software.
SWE-bench-style benchmarks mostly check library and service logic with headless tests, Terminal-Bench and InterCode use the agent as a user of a shell, and SWE-bench Multimodal~\cite{swe_bench_multimodal} targets browser GUIs whose issues carry screenshots.
None of them targets applications whose observable output is a terminal cell grid, where whether a verifier actually exercises that output becomes a separate evaluation question on its own (see Section~\ref{sec:related}).

This gap matters because visible symptoms such as stale displays, layout errors, navigation failures, or crashes may originate from different underlying mechanisms.
A TUI benchmark therefore needs real tasks that make symptoms, root causes, and repair difficulty directly analyzable.

To bridge this gap, we present TUIBench, a reproducible SWE-bench-style issue-resolution benchmark for textual user interface repair.
TUIBench contains 110 validated real-world issue-resolution instances from 11 actively maintained, test-backed open-source TUI projects.
It exposes an issue-derived problem statement and buggy repository checkout to the repair agent, then evaluates submitted patches using hidden fail-to-pass (F2P) and pass-to-pass (P2P) verifier tests.
We build TUIBench with the SWE-bench construction recipe~\cite{swe_bench} and adapt it to TUIs: we curate TUI issues with released rules and per-candidate decisions, audit what each verifier exercises, characterize the issues along two dimensions, and analyze why agents fail.
We also derive 15 symptom and 10 root-cause leaves, and evaluate eight configurations over three runs.

The evaluation yields three main observations.
First, current agents solve only a minority of TUIBench tasks.
The best configuration resolves \BestRate\% of instances on average over three runs, with a run-to-run standard deviation of at most \MaxSd points, and \NNever instances (\PNever\%) are never resolved in any of the \NAttempts attempts.
Second, taxonomy-conditioned results show that visible symptoms alone do not explain repair difficulty.
Repairs of screen-synchronization faults almost never succeed (\rRootScreenSynchronizationFault\%), while repairs of input-handling and Unicode-text faults often do.
Third, agents rarely observe the TUI they repair.
They run it in a terminal in only \ActTui\% of actions and \TrajTuiAll\% of trajectories.
In a coded sample, \FmGLocate\% of the failures repair the symptom rather than the fault.
Our contributions are:

\begin{itemize}[leftmargin=*]
    \item \textbf{A reproducible benchmark for TUI issue resolution.}
    We introduce TUIBench, an issue-resolution benchmark of 110 validated real-world TUI issues from 11 open-source projects.
    Each instance is constructed from a real issue report and accepted developer fix, and supports hidden-test evaluation with F2P/P2P verifier tests.
    We release the construction pipeline together with the decision for every candidate, and an audit of the verifiers shows which exercise terminal-level behavior and which only check state.

    \item \textbf{A taxonomy study of real-world TUI issues.}
    We characterize all 110 instances along two complementary dimensions: user-observable symptoms and implementation-level root causes.
    The resulting taxonomy contains 15 symptom leaves and 10 root-cause leaves, and two independent coders applied it with a released codebook.
    It shows that symptoms and root causes do not align one-to-one.
    Similar visible failures may require different repairs, motivating evaluation based on executable fixes rather than symptom labels alone.

    \item \textbf{A systematic evaluation of automated TUI repair.}
    We evaluate eight model--scaffold configurations over three runs and find that current LLM-based agent systems remain far from reliable.
    The best configuration resolves \BestRate\% of the instances, and we examine how the results vary across runs, repositories, and budgets.
    We further relate outcomes to the taxonomy and to coded agent trajectories.
    Our analysis identifies concrete gaps around temporal state propagation, screen synchronization, repairs that address the symptom rather than the fault, and TUI-level reproduction.
\end{itemize}

\section{Background}
\label{sec:background}

\subsection{Traditional Textual User Interfaces}

TUI is an interactive application that renders a persistent, screen-like interface inside a terminal.
Representative examples include terminal editors such as \textit{Vim} \cite{vim}, version-control and infrastructure tools such as \textit{lazygit} and \textit{K9s} \cite{lazygit,k9s}, and system monitors such as \textit{htop} \cite{htop}.
Unlike command-scoped CLIs, TUIs maintain interactive state across inputs, redraws, resizes, viewport changes, cursor movement, focus transitions, and streaming output.
Unlike GUIs, they project application state onto a terminal cell grid rather than graphical widgets.
We therefore view a TUI as a terminal-rendered state synchronization system whose application state, interaction state, and user-observed screen state must remain consistent.

\begin{figure}[t]
\centering
\includegraphics[width=\linewidth]{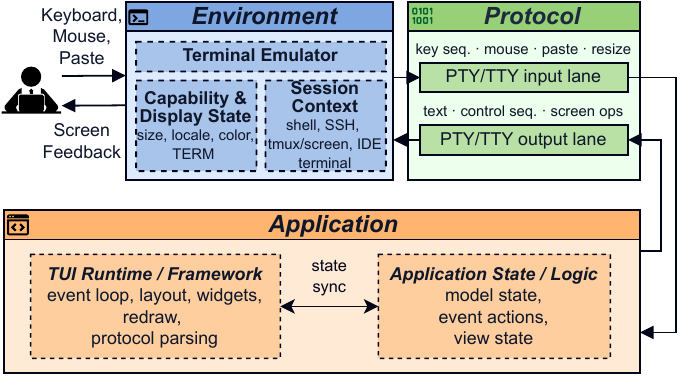}
\caption{Terminal-mediated TUI execution model.}
\label{fig:tui-execution-model}
\end{figure}

Figure~\ref{fig:tui-execution-model} models TUI behavior as a bidirectional terminal path.
User input reaches the application through the terminal environment and pseudoterminal (PTY)/teletypewriter (TTY) input lane, while rendered output returns through the PTY/TTY output lane and terminal display state.
Inside the application, the TUI runtime mediates event handling, layout, redraw, and protocol parsing while synchronizing with application state and logic.
This model is governed by terminal specifications and conventions, including ECMA-48 and xterm control sequences for cursor movement, styling, and screen control \cite{ecma48,xterm_control_sequences}, Unicode width semantics for character-cell layout \cite{unicode_standard,east_asian_width,wcwidth}, and terminal capability abstractions such as terminfo and ncurses \cite{terminfo,ncurses}.
In this study, we use the model to scope TUI issues as reported problems whose observable behavior depends on terminal-rendered interaction.

\subsection{\texorpdfstring{How TUI Issues Differ from CLI and GUI Issues}{How TUI Issues Differ from CLI and GUI Issues}}
\label{sec:tui-vs-gui-cli}

The three interface types differ in where the observable state lives and in how a test can reach it.
A CLI command runs, writes a stream, and exits, so a test compares output and exit status.
A GUI keeps its state in a widget tree that the toolkit exposes, so tests address widgets and receive structured events.
A TUI multiplexes text and control in-band over the PTY, and the terminal turns them into a monospace cell grid.
There is no widget tree, so a test must replay bytes and parse or emulate the screen.
Three TUIBench issues show the consequences.
In \textit{agent-deck}~\cite{agent_deck_issue_579}, a pane that previews another program copies that program's \texttt{CSI K} erase sequences, and the outer terminal paints the background past the pane border.
Clipping the text to the pane width does not help, because the erase sequence, not the text, paints past the border.
In \textit{jjui}~\cite{jjui_issue_526}, a highlighting pass rewrites cells that already carry a background, and the buffer treats the rewrite as an overwrite that clears wide CJK glyphs.
In \textit{DeepSeek-Reasonix}~\cite{deepseek_reasonix_issue_683}, the Ghostty terminal reports some keys with extended CSI keyboard encodings that the application does not decode, so ``@'' and ``\_'' cannot be typed.
None of the three defects has a widget-level counterpart; each depends on how the terminal renders or encodes bytes.

\subsection{Agent Textual User Interfaces}
\label{sec:agent-tui}

Agent TUIs extend traditional terminal interfaces with LLM-based software-engineering agents.
In tools such as \textit{Claude Code}, \textit{Codex CLI}, and \textit{Gemini CLI}~\cite{claude_code,codex_cli,gemini_cli}, users issue instructions while agents plan, invoke tools, execute commands, edit files, and report results in the terminal.
Agent TUIs therefore inherit traditional TUI concerns while introducing agent-mediated state that evolves through tool execution, repository edits, and conversational context~\cite{ai_coding_tool_pitfalls}.
Consequently, an agent TUI issue may appear as a rendering, input, or session failure while originating from stale context, tool parsing, shell execution, file tracking, or API failures.
Agent TUIs thus share the execution model of Fig.~\ref{fig:tui-execution-model} with classic TUIs, but they are younger, have more volatile dependencies, and follow different test practices.
TUIBench contains both (\NAiInst and \NOtherInst instances), and Section~\ref{sec:rq4} compares them.

\section{TUIBench Construction}

\begin{figure*}[t]
\centering
\includegraphics[width=\textwidth]{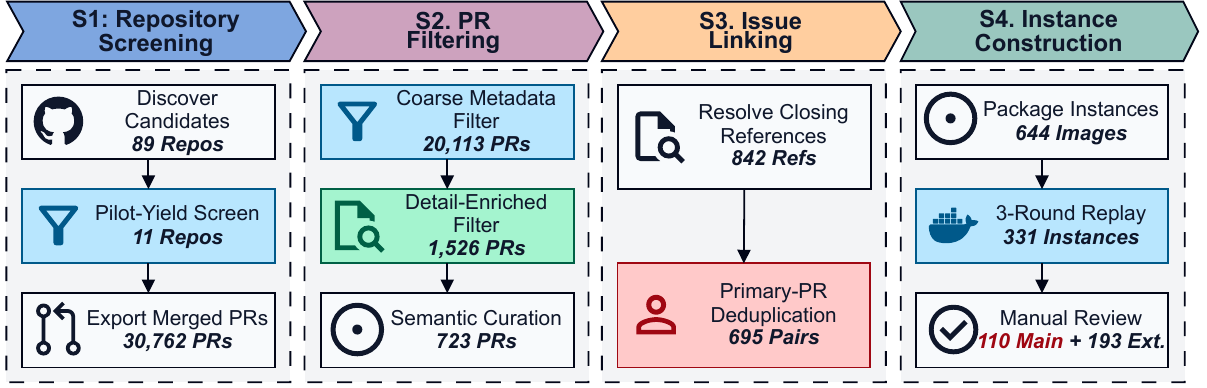}
\caption{Overview of the TUIBench construction pipeline.}
\label{fig:dataset-overview}
\end{figure*}

\label{sec:dataset-construction}

Following the SWE-bench family~\cite{swe_bench,multi_swe_bench,swe_bench_pro}, TUIBench casts real TUI issues as executable repair tasks.
In each task, an agent receives an issue-derived problem statement and a buggy repository, submits a patch, and is evaluated using hidden verifier tests.
Each instance separates agent-facing inputs, namely the issue text, source tree, dependency environment, and patch interface, from evaluator-only artifacts, namely the golden patch, test patch, hidden tests, and verification logs. 

\subsection{Methodology}
\label{sec:construction-method}

\begin{figure}[t]
\centering
\includegraphics[width=0.92\columnwidth]{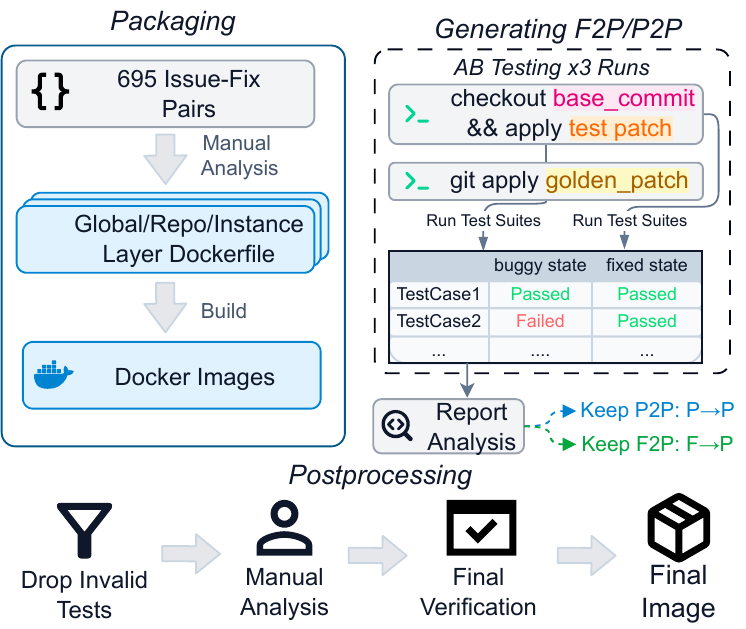}
\caption{Executable instance construction workflow.}
\label{fig:validation-protocol}
\end{figure}

Figures~\ref{fig:dataset-overview} and~\ref{fig:validation-protocol} illustrate the TUIBench construction process.
We fixed the filtering rules in the stage scripts and recorded each decision and its rationale.
The audit window spans from 2023-05-25 to 2026-05-25.

\textbf{Stage 1: Repository discovery and PR audit.}
We collected \NCandRepos candidate repositories in three batches: anchor repositories covering classic and AI-agent TUIs, mature terminal applications, and repositories returned by the GitHub query \texttt{topic:tui stars:>=1000} that were recently active and changed tests.
A pilot run of the pipeline kept the \NRepos repositories that yielded at least one validated instance, so TUIBench covers maintained TUI repositories in which executable instances can be built, rather than TUI projects in general (Section~\ref{sec:threats}).
From them we export all \NPRs merged PRs.

\textbf{Stage 2: PR filtering.}
A coarse filter matches blacklist terms (e.g., \textit{docs}, \textit{bump}) and whitelist terms (e.g., \textit{render}, \textit{crash}) against PR titles, labels, and branch names, and drops a PR only if a blacklist term matches and no whitelist term does (\NCoarse remain).
We then retrieve PR details through the GitHub API and apply a detail-enriched filter following the issue-linked, test-changing criteria adopted by SWE-bench and follow-on benchmarks~\cite{swe_bench,multi_swe_bench}.
A PR must close an issue, change both tests and non-test source, touch TUI-related terms or paths, and not be a feature addition (\NFine remain).
A semantic screening keeps PRs fixing existing terminal behavior with bounded changes (\NCurated{} PRs remain in total).

\textbf{Stage 3: Issue linking.}
We resolve the closing references of these PRs to issues, discard references to pull requests or inaccessible issues, and keep one PR per issue and one issue per PR, yielding \NPairs{} linked unique issue--fix pairs.

\textbf{Stage 4: Executable instance construction and validation.}
Figure~\ref{fig:validation-protocol} illustrates the final stage, including packaging, F2P/P2P generation, and postprocessing.
Each pair is packaged into a layered Docker image (base, language, repository, instance); packaging succeeds for \NPackaged pairs.
Following SWE-bench~\cite{swe_bench}, each issue-fix pair is converted into an executable issue-resolution instance using the merge commit, whose first parent is the base commit.
Non-test changes form the \textit{golden\_patch}, and test changes form the \textit{test\_patch}.

The F2P/P2P generation phase validates tests by replaying two states~\cite{swe_bench}.
The buggy state $B$ checks out \textit{base\_commit} and applies \textit{test\_patch}, while the fixed state $F$ additionally applies \textit{golden\_patch}.  For each repository, we adapt test commands from the project's continuous integration (CI) workflow and normalize test outputs into JUnit reports.
We run three alternating buggy/fixed validation rounds in the sequence $B_1,F_1,B_2,F_2,B_3,F_3$.
Let $\sigma_r(S,t)$ be the status of test $t$ in state $S \in \{B,F\}$ during run $r \in \{1,2,3\}$, where the status is one of $\{\mathrm{PASS},\mathrm{FAIL},\mathrm{ERROR},\mathrm{TIMEOUT},\mathrm{MISSING}\}$.  We derive candidate verifier sets as
\[
V_{\mathrm{F2P}}=\{t \mid \forall r,\ \sigma_r(B,t)=\mathrm{FAIL} \land \sigma_r(F,t)=\mathrm{PASS}\},
\]
and $V_{\mathrm{P2P}}$ analogously with $\sigma_r(B,t)=\mathrm{PASS}$.
P2P tests (median \MedianPtwoP per instance) guard against regressions.
Following flaky-test studies~\cite{Luo2014Flaky,Bell2018DeFlaker}, tests with inconsistent statuses are treated as flaky and removed.
Tests that produce \textsc{Error}, \textsc{Timeout}, or \textsc{Missing} in any run are rejected.
Final verification repeats the fixed-state replay and retains an instance only if every declared F2P and P2P test passes in all three fixed-state runs.
Of the \NPackaged packaged pairs, \NValidated pass this replay; the others lack a stable F2P test (\NNoFtwoP) or a replayable harness (\NHarness).
A final manual review checks issue--test alignment, the patch split, TUI relevance, and oracle leakage in the problem statement, retaining \NRetained{} fully validated instances.

\textbf{Main and extension sets.}
The main benchmark, used in all analyses, consists of 110 instances built under essentially the same criteria before the rules were frozen and before any experiment.
Because Neovim yields far more candidates than any other repository, we limited it to issues up to \#30112 to keep its share small.
Re-running the pipeline with the frozen rules retains \NRetained instances, all 110 among them.
The other \NExt are released as TUIBench-Ext rather than added to the main benchmark; \NExtNeovim of them come from Neovim, which would account for \NvimShareAll\% of a combined set.
The main benchmark is thus a fixed evaluation set, not a random sample of the \NRetained.

\textbf{Selection bias of the F2P requirement.}
Compared with TUIBench, the \NNoFtwoP candidates lacking a stable F2P test have more Interaction Failures (\SelInterExcl\% vs.\ \SelInterBench\%) and similar Rendering Failures (\SelRenderExcl\% vs.\ \SelRenderBench\%), with no significant symptom difference ($\chi^2=\SelChi$, df${}=3$, $p=\SelP$).

\subsection{\texorpdfstring{Oracle Coverage}{Oracle Coverage}}
\label{sec:oracles}

An issue counts as reproduced when its F2P tests fail on $B$ and pass on $F$ in all three rounds and manual review confirms that they check the reported behavior.
Table~\ref{tab:oracle} classifies each of these F2P tests by what it exercises.
Each test was labeled from its patch code; an LLM proposed labels with evidence quotes, and an author confirmed all \NFtwoPTests labels.

\begin{table}[t]
\centering
\caption{Audited behavioral properties of fail-to-pass tests; a test can carry several labels.}
\label{tab:oracle}
\scriptsize
\setlength{\tabcolsep}{3pt}
\begin{tabular*}{\columnwidth}{@{\extracolsep{\fill}}lrr@{}}
\toprule
\textbf{Oracle label} & \textbf{Instances} & \textbf{F2P tests} \\
\midrule
PTY or child-process interaction & 3 (2.7\%) & 3 (0.8\%) \\
Key or event replay & 33 (30.0\%) & 53 (14.8\%) \\
Terminal size fixed or varied & 29 (26.4\%) & 45 (12.5\%) \\
Screen / rendered-output assertion & 42 (38.2\%) & 78 (21.7\%) \\
Cursor / viewport / scroll & 19 (17.3\%) & 35 (9.7\%) \\
Escape / control sequence & 13 (11.8\%) & 34 (9.5\%) \\
Unicode width / grapheme & 10 (9.1\%) & 23 (6.4\%) \\
Session / child lifecycle & 4 (3.6\%) & 5 (1.4\%) \\
Terminal env. / session variables & 5 (4.5\%) & 27 (7.5\%) \\
TUI state or event logic & 46 (41.8\%) & 108 (30.1\%) \\
Ordinary unit / integration logic & 15 (13.6\%) & 122 (34.0\%) \\
\midrule
Union: PTY, replay, size, screen & 63 (57.3\%) & 114 (31.8\%) \\
\quad + cursor, control seq., session & 74 (67.3\%) & 168 (46.8\%) \\
\quad + Unicode width (any UI oracle) & 79 (71.8\%) & 182 (50.7\%) \\

\bottomrule
\end{tabular*}
\end{table}

Table~\ref{tab:oracle} shows that \OraAnyInst instances (\OraAnyInstPct\%) have at least one UI-level oracle.
Screen or rendered-output assertions appear in \OraScreenRenderAssertInst instances, event replay in \OraKeyEventReplayInst, and fixed or varied terminal sizes in \OraTerminalSizeInst.
Of the F2P tests, \OraMechRender render in memory, \OraMechEvent inject synthetic events, and \OraMechEmu use a headless terminal emulator such as Neovim's test screen.
Only \OraMechPty drive a PTY, one live and one mocked.
The third test with the PTY/process label starts a child Neovim whose screen is read through Neovim's test screen.
The remaining \OraNoUiInst instances, \OraNoUiReasonix of them from DeepSeek-Reasonix and \OraNoUiStateDisplay of them State Display Failures, are verified at the state or function level, for example through a reducer that must mark a plan step as running.
TUIBench thus checks TUI behavior at the level of the UI model and rendered frame rather than in a live terminal.
A resolved instance is an evaluator-accepted repair at that level, not a fix confirmed in a live terminal.
Instances with a UI-level oracle are resolved somewhat more often than those verified only at the state level, at \RateUiOracle\% vs.\ \RateNoUiOracle\% of all attempts, so the state-level instances do not make the benchmark easier on average.

\subsection{Repository-Level Characteristics of TUIBench}

Table~\ref{tab:dataset-composition} summarizes TUIBench: 110 instances from 11 repositories in five languages, spanning editors, developer tools, terminal managers, and AI-agent interfaces.
Most are actively maintained with tens to hundreds of thousands of lines of code, and instances carry a median of \MedianPtwoP regression tests.
Because three repositories supply \TopThreeShare\% of instances, Section~\ref{sec:rq4} also reports resolved rates per repository.

\begin{table*}[t]
\centering
\caption{Repository statistics and instance composition of TUIBench. \#Stars are GitHub star counts queried on 2026-06-22; verifier tests: mean / median per instance.}
\label{tab:dataset-composition}
\tiny
\setlength{\tabcolsep}{2.2pt}
\renewcommand{\arraystretch}{0.94}
\resizebox{\textwidth}{!}{%
\begin{tabular}{@{}llllrrrrrrrrrr@{}}
\toprule
\multicolumn{5}{c}{\textbf{Repository}} &
\multicolumn{2}{c}{\textbf{Scale}} &
\multicolumn{1}{c}{\textbf{Instance}} &
\multicolumn{1}{c}{\textbf{Issue}} &
\multicolumn{3}{c}{\textbf{Fix Patches}} &
\multicolumn{2}{c}{\textbf{Verifier Tests}} \\
\cmidrule(lr){1-5}\cmidrule(lr){6-7}\cmidrule(lr){8-8}\cmidrule(lr){9-9}\cmidrule(lr){10-12}\cmidrule(lr){13-14}
\textbf{Org/Repo} & \textbf{Language} & \textbf{Domain} & \textbf{Framework} &
\textbf{\#Stars} &
\textbf{\#Files} & \textbf{\#LOC} &
\textbf{\#Instances} & \makecell{\textbf{Avg. Len.}} &
\textbf{Avg. \#Lines} & \textbf{Avg. \#Hunks} & \textbf{Avg. \#Files} &
\textbf{\#P2P} & \textbf{\#F2P} \\
\midrule
\textit{esengine/DeepSeek-Reasonix} & TypeScript & AI Coding Agent & Custom TypeScript TUI & 23.7k & 754 & 133.6k & 39 & 1,278 & 65.7 & 5.1 & 2.6 & 2,812 / 2,649 & 3.4 / 3 \\
\textit{neovim/neovim} & C & Terminal Editor & Vim terminal UI & 100.6k & 196 & 235.9k & 23 & 2,550 & 18.3 & 3.5 & 1.6 & 7,630 / 7,664 & 1.1 / 1 \\
\textit{google-gemini/gemini-cli} & TypeScript & AI Coding Agent & Ink & 105.5k & 863 & 183.8k & 14 & 1,853 & 50.2 & 6.7 & 2.6 & 3,857 / 4,115 & 7.9 / 2 \\
\textit{asheshgoplani/agent-deck} & Go & Terminal/Session Mgmt. & Bubble Tea & 331 & 268 & 90.1k & 8 & 1,187 & 88.0 & 4.4 & 2.5 & 3,098 / 3,035 & 2.8 / 2.5 \\
\textit{dlvhdr/gh-dash} & Go & Version Control & Bubble Tea & 11.9k & 116 & 19.7k & 7 & 1,529 & 30.1 & 2.6 & 1.4 & 504 / 604 & 2.4 / 2 \\
\textit{idursun/jjui} & Go & Developer Workflow & Bubble Tea & 2.0k & 112 & 13.5k & 6 & 954 & 24.0 & 3.8 & 3.0 & 406 / 499 & 2.0 / 1 \\
\textit{jesseduffield/lazygit} & Go & Version Control & gocui & 79.5k & 1,955 & 431.4k & 4 & 2,909 & 49.5 & 8.8 & 2.2 & 1,247 / 1,117 & 2.5 / 2 \\
\textit{openai/codex} & Rust & AI Coding Agent & Custom Rust TUI & 92.6k & 788 & 234.6k & 4 & 841 & 944.8 & 51.0 & 6.8 & 1,351 / 1,400 & 4.0 / 3 \\
\textit{zellij-org/zellij} & Rust & Terminal/Session Mgmt. & Custom Rust TUI & 33.8k & 150 & 87.0k & 3 & 466 & 14.7 & 3.3 & 2.0 & 672 / 690 & 2.7 / 2 \\
\textit{anomalyco/opencode} & TypeScript & AI Coding Agent & opentui & 177.2k & 826 & 151.9k & 1 & 2,233 & 10.0 & 1.0 & 1.0 & 832 / 832 & 3.0 / 3 \\
\textit{darrenburns/posting} & Python & Developer Workflow & Textual & 12.1k & 75 & 9.5k & 1 & 293 & 32.0 & 6.0 & 5.0 & 173 / 173 & 1.0 / 1 \\

\midrule
\textbf{Total} & -- & -- & -- & -- & -- & -- & \textbf{110} & -- & -- & -- & -- & \MedianPtwoP{} (median) & \NFtwoPTests{} (sum) \\
\bottomrule
\end{tabular}%
}
\end{table*}

\section{Taxonomy Study: Characterizing TUI Issues}
\label{sec:taxonomy-study}

This section characterizes the 110 validated TUIBench issues along three dimensions: user-observable symptoms (RQ1), implementation-level root causes (RQ2), and the relationships between symptoms and root causes (RQ3).

\subsection{Methodology}
\label{sec:tax-method}

\textbf{Construction.}
We constructed the symptom and root-cause taxonomies through manual qualitative coding, following grounded-theory and qualitative software-engineering guidelines~\cite{Glaser1967,grounded_theory,Seaman1999} and prior taxonomy-based studies of real software issues~\cite{Quan2022,Shi2022,bugs_in_pods}.
We combined open coding with a fixed top level for root causes.
The four root-cause domains follow the layers of Fig.~\ref{fig:tui-execution-model} and were fixed in advance, whereas all root-cause leaves and all symptom categories emerged from open coding, which avoids imposing CLI or GUI categories.
Two of the authors with hands-on experience in TUI development independently coded all 110 issues from the issue report and discussion, the linked PR, the fix patch, and the tests.
In the reconciliation rounds that followed, in which a third author took part and decided disagreements that remained, the coders first agreed on each issue's root-cause domain and then on its leaf.
Most symptom disagreements concerned granularity.
We merged synonyms, such as \textit{BrokenKeybinding} and \textit{InputHandlingFailure} into Input Failure, and split mixed codes, such as \textit{InputEncodingFailure} into Input Failure and Text Encoding Failure.
A 20-leaf root-cause draft was collapsed to 10 leaves, and the largest disagreement group, Screen Synchronization vs.\ Layout Projection, produced an explicit boundary rule: a fault is Screen Synchronization if a full repaint from correct state would remove the symptom.

\textbf{Independent application.}
The construction labels served only to write a codebook, which these three authors derived from them.
It fixes the 4+15 symptom and 4+10 root-cause structure with definitions, an ordered decision procedure, boundary rules, and worked examples.
The examples come from \NDev development issues, and the remaining \NHeldout issues are held out so that agreement is not measured on issues the codebook illustrates.
Two further coders who had not taken part in the construction labeled all 110 instances independently with this codebook, without LLM assistance and without access to the construction labels.
Each coder worked from a packet with the issue, the discussion, the fix PR, both patches, and the F2P test names.
On the held-out issues, Cohen's $\kappa$~\cite{Cohen1960} is \KappaSymLeaf for symptom leaves, with 95\% bootstrap CI \KappaLoSymLeaf--\KappaHiSymLeaf, and \KappaRootLeaf (\KappaLoRootLeaf--\KappaHiRootLeaf) for root-cause leaves.
At the domain level, $\kappa$ is \KappaSymDom and \KappaRootDom, respectively.
The most frequent confusions are Input vs.\ Navigation Failure, and State Management vs.\ Layout Projection, Presentation Contract, or Screen Synchronization.
The third author adjudicated the \NAdjudicated instances with any disagreement and recorded a rationale for each.
These adjudicated labels, not the construction labels, are the final labels used in this paper.
We publish the codebook and adjudicated labels in the TUIBench repository.

\subsection{RQ1: User-Observable Symptoms of TUI Issues}
\begin{figure}[t]
\centering
\includegraphics[width=\columnwidth]{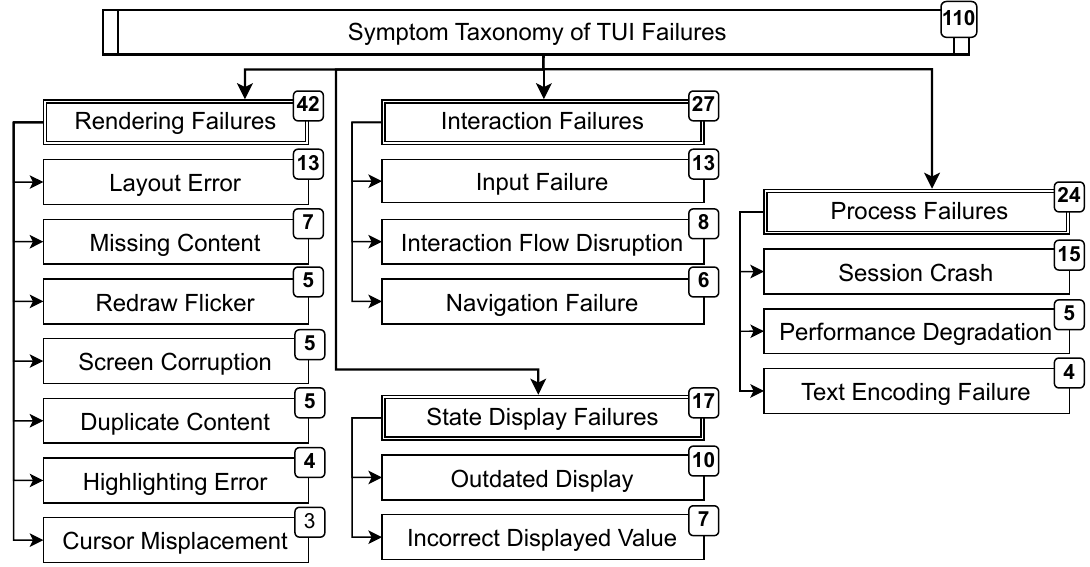}
\caption{Symptom taxonomy for TUI issues in TUIBench.}
\label{fig:symptom-taxonomy}
\end{figure}

We identified 15 symptom leaves that capture the first visible failure mode reported or reproduced by users, rather than the implementation fault that causes it (Fig.~\ref{fig:symptom-taxonomy}).

\textbf{Rendering Failures.}
This domain accounts for \nSymDomRenderingFailures instances (\pSymDomRenderingFailures\%) and captures visible mismatches in terminal output after the application attempts to draw or refresh a frame.
For example, in \textit{opencode}~\cite{opencode_issue_11513}, nested Markdown fences pushed tool output past its intended transcript code block.

\textbf{Interaction Failures.}
This domain accounts for \nSymDomInteractionFailures instances (\pSymDomInteractionFailures\%) and occurs when user actions are accepted by the terminal session but do not produce the expected local TUI behavior.
In \textit{agent-deck}~\cite{agent_deck_issue_344}, single-letter shortcuts intercepted text typed into the New Session modal dialog form.

\textbf{State Display Failures.}
This domain accounts for \nSymDomStateDisplayFailures instances (\pSymDomStateDisplayFailures\%) and is not primarily visual damage: the UI renders cleanly, but the semantic value shown to the user is outdated or incorrect.
In the \textit{DeepSeek-Reasonix} plan-panel case~\cite{deepseek_reasonix_issue_1441}, later steps were marked complete internally, but the TUI continued to show only the first step as done.

\textbf{Process Failures.}
This domain accounts for \nSymDomProcessFailures instances (\pSymDomProcessFailures\%) and becomes visible when the TUI session terminates, slows down, or corrupts text before it can be presented as a stable screen state.
For example, the \textit{gh-dash} progress-bar case~\cite{gh_dash_issue_795} crashed with \textit{strings: negative Repeat count}.

\rqfinding{1}{TUI failures are not limited to crashes or visual defects.
Symptoms span rendering, interaction, state display, and process behavior, led by Rendering Failures.}

\subsection{RQ2: Root Causes of TUI Issues}
\begin{figure}[t]
\centering
\includegraphics[width=\columnwidth]{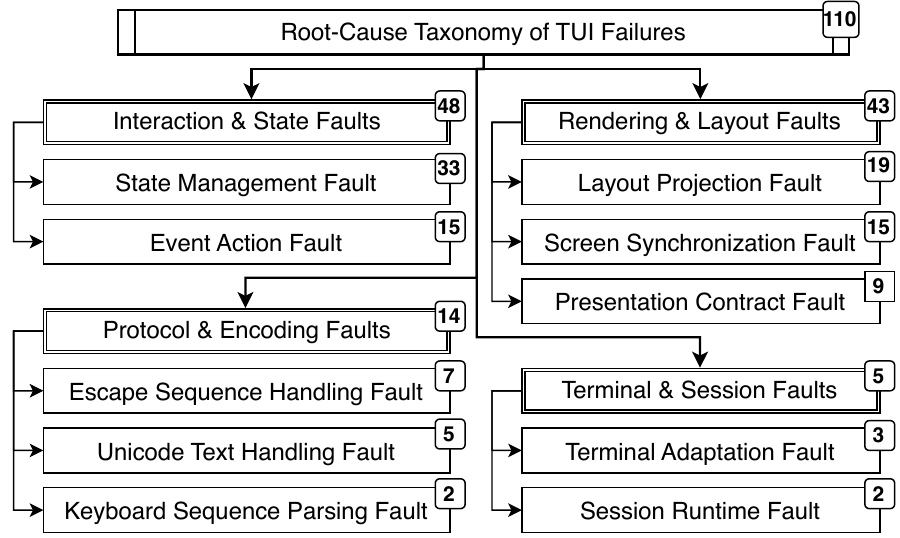}
\caption{Root-cause taxonomy for TUI issues in TUIBench.}
\label{fig:root-cause-taxonomy}
\end{figure}

We identified 10 root-cause leaves locating the mechanism where the first semantic inconsistency occurs (Fig.~\ref{fig:root-cause-taxonomy}).

\textbf{Interaction \& State Faults.}
This domain accounts for \nRootDomInteractionStateFaults instances (\pRootDomInteractionStateFaults\%) and involves mechanisms that maintain authoritative state, derive view state, route input events, and dispatch user-visible actions before rendering begins.
\textit{State Management Fault} covers authoritative state, derived state, local view state, context propagation, and transient lifecycle management.
\textit{Event Action Fault} covers input routing, focus/mode dispatch, keybinding namespaces, action guards, and advertised affordances.
Control flow separates the two: a handler that selects no outcome or the wrong one is an Event Action Fault.
A correctly selected handler that writes wrong state or omits a follow-up update is a State Management Fault.

\textbf{Rendering \& Layout Faults.}
This domain accounts for \nRootDomRenderingLayoutFaults instances (\pRootDomRenderingLayoutFaults\%) and synchronizes terminal frames and projects structured application state into terminal geometry.
\textit{Screen Synchronization Fault} covers repaint timing, dirty-region invalidation, cursor/viewport synchronization, wrapped-row accounting, and scrollback coordination.
\textit{Layout Projection Fault} covers width and height budgets, window boundaries, truncation, negative sizes, pane projection, and wrapping.
\textit{Presentation Contract Fault} covers theme tokens, highlight assumptions, markdown containment, and Select Graphic Rendition (SGR) style boundaries across frames.

\textbf{Protocol \& Encoding Faults.}
This domain accounts for \nRootDomProtocolEncodingFaults instances (\pRootDomProtocolEncodingFaults\%) and arises at the boundary between terminal byte streams and application-level text or key semantics.
\textit{Escape Sequence Handling Fault} covers Operating System Command (OSC), Control Sequence Introducer (CSI), SGR, and related control sequences.
\textit{Keyboard Sequence Parsing Fault} covers terminal-specific key encodings, such as PowerShell back-tab sequences missed by \textit{DeepSeek-Reasonix}~\cite{deepseek_reasonix_issue_373}.
\textit{Unicode Text Handling Fault} covers width, grapheme, codepoint, byte-offset, and Unicode escape-literal mistakes.
In the \textit{gemini-cli} Unicode-truncation case~\cite{gemini_cli_issue_22753}, truncation by JavaScript string index split UTF-16 surrogate pairs in half.

\textbf{Terminal \& Session Faults.}
This domain accounts for \nRootDomTerminalSessionFaults instances (\pRootDomTerminalSessionFaults\%) and originates in the execution environment in which the application and terminal communicate.
\textit{Terminal Adaptation Fault} covers capability detection, terminal-mode negotiation, clear-screen semantics, and renderer fallback decisions.
One \textit{gemini-cli} terminal-adaptation case~\cite{gemini_cli_issue_14426} missed environments such as tmux, GNU screen, dumb terminals, and JetBrains terminals.
\textit{Session Runtime Fault} covers surrounding runtime issues, such as missing propagation of \textit{TERM} and \textit{COLORTERM} to spawned editors in \textit{gemini-cli}~\cite{gemini_cli_issue_20444}.

\textbf{TUI-Specific Root Causes.}
The symptom leaves largely have GUI counterparts: GUI defect classifications~\cite{gui_defects} also separate layout, content, and interaction defects, and Owl Eyes~\cite{owl_eyes} detects display issues such as text overlap and missing images on mobile screens.
The root causes are where TUIs differ.
The Protocol \& Encoding and Terminal \& Session domains cover \nRootDomProtocolEncodingFaults and \nRootDomTerminalSessionFaults instances and have no widget-toolkit counterpart.
GUI toolkits measure text, decode input, and manage display capabilities; TUIs do this themselves.

\rqfinding{2}{TUI root causes concentrate in interaction/state and rendering/layout mechanisms.
Smaller but TUI-specific groups involve protocol, encoding, terminal, and session faults.
Repair requires reasoning across event dispatch, state transitions, terminal geometry, and runtime assumptions.}

\subsection{RQ3: Symptom--Root-Cause Relationships}
To analyze how observable failures relate to implementation fault sources, we cross-tabulated the agreed symptom and root-cause labels at both top-level and leaf-level granularity.
The relationship is strongly many-to-many.
No symptom domain maps exclusively to one root-cause domain.
Among the \nSymDomRenderingFailures Rendering Failures, \MatRenderRL originate in Rendering \& Layout Faults, while the remaining \MatRenderOther originate elsewhere.
Process Failures are similarly distributed.
Among the \nSymDomProcessFailures Process Failures, \MatProcRL originate in Rendering \& Layout Faults.

State Display Failures are the most concentrated.
Among the \nSymDomStateDisplayFailures State Display Failures, \MatStateIS originate in Interaction \& State Faults.
Interaction Failures are also concentrated in Interaction \& State Faults.
Of the \nSymDomInteractionFailures Interaction Failures, \MatInterIS originate directly from Interaction \& State Faults overall.

At the leaf level, the strongest descriptive relationships correspond to symptoms whose observable boundary is close to the faulty mechanism.
Among the \nSymInputFailure \textit{Input Failure} cases, \LeafInputEvent map to \textit{Event Action Fault} because keys, shortcuts, and paste operations usually fail at the event-dispatch layer.
All \nSymOutdatedDisplay \textit{Outdated Display} cases and \LeafIncorrectState of the \nSymIncorrectDisplayedValue \textit{Incorrect Displayed Value} cases map to \textit{State Management Fault}.
\textit{Redraw Flicker} (\LeafFlickerSync/\nSymRedrawFlicker) and \textit{Performance Degradation} (\LeafPerfSync/\nSymPerformanceDegradation) map to \textit{Screen Synchronization Fault} via repeated redraws or broad invalidation; \LeafCorruptEsc of \nSymScreenCorruption \textit{Screen Corruption} cases involve escape sequences.

Other symptoms are less diagnostic.
Among the \nSymLayoutError \textit{Layout Error} cases, only \LeafLayoutProj map to \textit{Layout Projection Fault}.
Formatting symptoms can also stem from presentation contracts, Unicode width handling, or state/action logic.
The \nSymNavigationFailure \textit{Navigation Failure} cases span \LeafNavRoots roots, and the \nSymSessionCrash \textit{Session Crash} cases span \LeafCrashRoots, led by layout projection faults (\LeafCrashProj{} of the \nSymSessionCrash{} cases).

\rqfinding{3}{TUI symptoms and root causes are many-to-many.
State-display and input symptoms localize faults better, while rendering, navigation, and process symptoms aggregate multiple layers.
This motivates executable repair evaluation beyond visible symptom labels alone.}

\section{Evaluation}
\label{sec:evaluation}

This section evaluates automated TUI issue repair on TUIBench.
We evaluate how effective and efficient LLM repair agents are on TUIBench (RQ4), how outcomes vary by taxonomy category (RQ5), and why agents fail (RQ6).

\subsection{Experimental Setup}
\label{sec:evaluation-setup}

\textbf{Evaluation protocol.}
Each agent receives only an issue-derived task and the buggy repository checkout, then submits one source patch.
Under hidden-test evaluation~\cite{swe_bench,multi_swe_bench,swe_bench_pro}, the patch must apply, pass the issue-revealing tests, and preserve P2P regression tests.
The agent sees the issue title and body, a checkout of the base commit whose git history is removed when the image is built, the installed dependencies, and the repository's existing tests.
Agent containers run without Internet access during each agent repair attempt.

\textbf{Agent scaffolds and models.}
We evaluate two repair scaffolds, mini-SWE-agent and OpenHands~\cite{mini_swe_agent_swebench,openhands}.
Each scaffold is paired with four LLMs: \textit{GPT-5.6-Sol}~\cite{openai_models}, \textit{Claude-Opus-4.8}~\cite{anthropic_claude_opus}, \textit{DeepSeek-V4.1-Flash-1017}~\cite{deepseek_models}, and \textit{MiMo-V2.6-Pro}~\cite{xiaomi_mimo}.
Together these form eight configurations.

\textbf{Run settings.}
Each configuration is run three times, independently, on each of the 110 instances, which gives \NAttempts attempts.
Each scaffold keeps its native SWE-bench stopping limit: 250 steps for mini-SWE-agent~\cite{mini_swe_agent_swebench,Xia2025LiveSWEAgent} and 100 iterations for OpenHands~\cite{openhands,Shum2025SWERM,Bouzenia2025TARTrajectories}.
Both scaffolds also stop an attempt once it has cost \$5.
Because these control knobs are not semantically identical, we interpret them only as scaffold-specific stopping limits, and Section~\ref{sec:rq4} reports how often each stopping limit is actually reached.

The adapted upstream prompts ask for minimal non-test source changes, forbid editing tests and harness files, and encourage focused reproduction, including temporary TUI-oriented checks under non-interactive timeouts.

\textbf{Metrics.}
An attempt is resolved if it ended normally, its patch was verified, and every F2P and P2P test passed.
Attempts stopped at a step, iteration, or cost limit count as unresolved, regardless of their partial diff.
For each configuration we report the resolved rate per run, its mean and sample standard deviation over the three runs, and a 95\% confidence interval from an instance-level bootstrap with 10,000 resamples~\cite{efron1993bootstrap}.
We also report pass@3 (resolved in at least one run) and pass$^3$ (resolved in all three runs)~\cite{tau_bench}.
Differences between configurations are tested with a paired sign-flip permutation test on per-instance resolved rates with Holm correction~\cite{holm1979}.
We also report calls, context length (last call tokens), cached input share, and cost at 2026-11-05 list prices.

\subsection{RQ4: How Effective and Efficient Are Current Methods in Resolving TUI Issues?}
\label{sec:rq4}

\begin{table*}[t]
\centering
\caption{Effectiveness and resource use across three runs per configuration. SD: sample standard deviation over the three runs.}
\label{tab:overall-evaluation}
\scriptsize
\setlength{\tabcolsep}{4.5pt}
\begin{tabular*}{\textwidth}{@{\extracolsep{\fill}}llrrrrrrrrr@{}}
\toprule
& & \multicolumn{5}{c}{\textbf{Effectiveness (\%)}} & \multicolumn{4}{c}{\textbf{Resource use per attempt}} \\
\cmidrule(lr){3-7}\cmidrule(lr){8-11}
\textbf{Model} & \textbf{Scaffold} & \textbf{\#Res. (runs)} & \textbf{Mean $\pm$ SD} & \textbf{95\% CI} & \textbf{pass@3} & \textbf{pass$^3$} & \textbf{Calls} & \textbf{Context (k)} & \textbf{Cached (\%)} & \textbf{Cost (\$)} \\
\midrule
\textit{Claude-Opus-4.8} & mini-SWE-agent & 37/35/36 & 32.7 $\pm$ 0.9 & [25.1, 40.6] & 40.0 & 21.8 & 45.0 & 69.4 & 93.3 & 1.86 \\
\textit{DeepSeek-V4.1-Flash-1017} & mini-SWE-agent & 45/39/43 & 38.5 $\pm$ 2.8 & [30.3, 47.0] & 47.3 & 29.1 & 61.1 & 105.2 & 96.6 & 0.05 \\
\textit{GPT-5.6-Sol} & mini-SWE-agent & 38/34/42 & 34.5 $\pm$ 3.6 & [26.4, 43.3] & 39.1 & 30.0 & 17.6 & 46.9 & 88.7 & 0.85 \\
\textit{MiMo-V2.6-Pro} & mini-SWE-agent & 43/44/43 & 39.4 $\pm$ 0.5 & [31.2, 47.9] & 48.2 & 31.8 & 106.6 & 162.6 & 96.4 & 0.24 \\
\textit{Claude-Opus-4.8} & OpenHands & 31/37/28 & 29.1 $\pm$ 4.2 & [21.5, 37.0] & 36.4 & 20.0 & 45.9 & 91.3 & 88.3 & 2.44 \\
\textit{DeepSeek-V4.1-Flash-1017} & OpenHands & 39/38/40 & 35.5 $\pm$ 0.9 & [27.6, 43.6] & 44.5 & 24.5 & 76.2 & 126.0 & 91.0 & 0.06 \\
\textit{GPT-5.6-Sol} & OpenHands & 34/33/36 & 31.2 $\pm$ 1.4 & [23.0, 39.4] & 36.4 & 23.6 & 41.1 & 99.3 & 96.0 & 2.80 \\
\textit{MiMo-V2.6-Pro} & OpenHands & 22/23/22 & 20.3 $\pm$ 0.5 & [13.9, 27.0] & 29.1 & 11.8 & 75.5 & 175.2 & 87.8 & 0.21 \\

\bottomrule
\end{tabular*}
\end{table*}

Across all configurations (Table~\ref{tab:overall-evaluation}), mean resolved rates range from \WorstRate\% to \BestRate\%, showing that current agents solve only a minority of executable TUI issue-resolution tasks.
Even pass@3 stays at or below \BestPassThree\%, the standard deviation over the three runs is at most \MaxSd points, and \PooledRate\% of all \NAttempts attempts are resolved.
The configurations are also closer than their means suggest: after Holm correction, only \NPairSig of the \NPairTests pairwise differences are significant, all involving one of the two \textit{MiMo-V2.6-Pro} configurations at either end of the range.

\begin{figure}[t]
\centering
\setlength{\tabcolsep}{1pt}
\begin{tabular}{@{}cc@{}}
\begin{minipage}[b]{0.44\columnwidth}
\centering
\includegraphics[width=\linewidth]{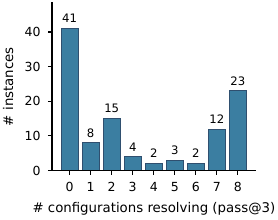}\\[-2pt]
{\scriptsize\textbf{(a) Task solvability}}\\[4pt]
\includegraphics[width=\linewidth]{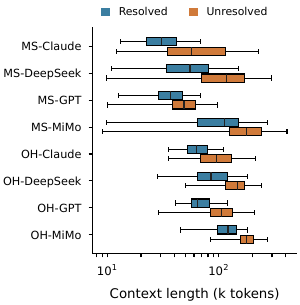}\\[-2pt]
{\scriptsize\textbf{(c) Context length by outcome}}
\end{minipage} &
\begin{minipage}[b]{0.55\columnwidth}
\centering
\includegraphics[width=\linewidth]{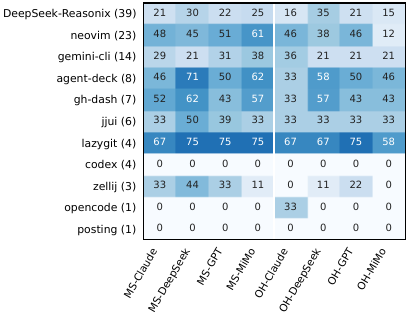}\\[-2pt]
{\scriptsize\textbf{(b) Resolved rate (\%) by repository}}\\[4pt]
\includegraphics[width=\linewidth]{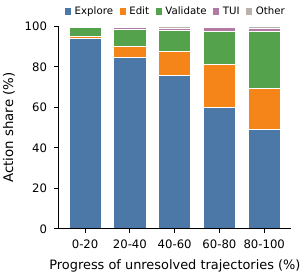}\\[-2pt]
{\scriptsize\textbf{(d) Actions of unresolved attempts}}
\end{minipage}
\end{tabular}
\caption{RQ4 overview across all \NAttempts attempts: task solvability, repository performance, effort, and external command-action distribution.}
\label{fig:rq4-dashboard}
\end{figure}

\textbf{Shared difficulty.} Figure~\ref{fig:rq4-dashboard}(a) shows that the overall limitation is shared across configurations.
\NNever instances are never resolved in any of their 24 attempts.
Conversely, \NAllEight instances are resolved by all eight configurations in at least one run, and the remaining \NSomeConfigs instances are solved by only a subset of configurations.
Their single-run union resolves \UnionRunMin--\UnionRunMax instances, so these failures are not due to run-to-run noise.

\textbf{Repositories.}
Rates vary widely across repositories (Fig.~\ref{fig:rq4-dashboard}(b)): among those with at least three instances, from \RepoMinRate\% (\RepoMinName) to \RepoMaxRate\% (\RepoMaxName), with a macro-average of \RepoMacro\% against the pooled \PooledRate\%.
AI-agent TUIs are harder than the others, at \RateAi\% vs.\ \RateOther\% in \NCfgAiLower of 8 configurations.
The gap persists without the largest repository of each group: \RateAiNoReasonix\% on the other \NAiNoReasonix AI-agent instances vs.\ \RateOtherNoNeovim\% on the other \NOtherNoNeovim instances.
DeepSeek-Reasonix and Neovim, the two largest repositories, are resolved in \RepoRateReasonix\% and \RepoRateNeovim\% of attempts.
Without both, the pooled rate rises only to \RateNoBoth\%, and no single configuration exceeds \MaxRateNoBoth\% on average.

\textbf{Budgets.}
Limits rarely decide mini-SWE-agent outcomes: at most \LimitMsMax\% of its attempts stop at a limit, and at least \WithinFiftyMsMin\% of its resolved attempts use less than half of the step limit.
OpenHands stops at a limit in \LimitOhMin--\LimitOhMax\% of the attempts.
Since at least \WithinNinetyMin\% of all resolved attempts finish before 90\% of the call limit, a larger budget would likely extend mostly attempts that are already failing to converge in time.

\textbf{Effort.}
Figure~\ref{fig:rq4-dashboard}(c) shows that, in all \NEffortHigher configurations, unresolved attempts reach longer context lengths than resolved ones: failing agents keep working without converging on a fix.
Cost does not track effectiveness either: it ranges from \$\CostMsDs to \$\CostOhGp per attempt, while resolved rates differ far less.

\textbf{Where the effort goes.}
Figure~\ref{fig:rq4-dashboard}(d) explains where this extra effort goes.
We classify each external repository action as exploration/localization, editing, generic validation/build, TUI-level reproduction/inspection, or other shell activity.
TUI-level actions run a program in a real or pseudo terminal, multiplexer, or emulator and read the screen.
Rules label all \NShellCommands shell commands, an LLM reviews ambiguous ones against the codebook, and all reviewed labels were manually checked.
On \ActSample manually labeled commands, \ActPerClass drawn from each predicted class and \ActKeywordNeg that mention a terminal tool but are not labeled TUI, the labels reach a stratum-weighted accuracy of \ActAcc (CI \ActAccLo--\ActAccHi) and find every TUI command.
Over all attempts, \ActExplore\% of actions explore or localize, \ActEdit\% edit, \ActValidate\% build or test, and only \ActTui\% run or inspect the TUI.
Only \TrajTuiAll\% of the trajectories contain a TUI-level action at all, and these \NWithTui attempts are not resolved more often than the others (\RateWithTui\% vs.\ \RateWithoutTui\%), so running the TUI alone does not make a repair succeed.
Failed trajectories are dominated by exploration early on, accounting for \BinOneExplore\% of actions in the first fifth.
Although editing and validation increase later, the final interval still contains \BinFiveExplore\% exploration/localization and \BinFiveValidate\% generic validation/build.
Explicit TUI-level reproduction or inspection accounts for only \BinFiveTui\% of actions.

\rqfinding{4}{Current agents remain far from reliable TUI repair.
The best configuration resolves \BestRate\% of the tasks on average over three runs, \NNever tasks are never resolved, and this holds across runs and repositories.
Failures tend to spend effort on source search and conventional validation rather than TUI-level reproduction or screen-state inspection.}

\subsection{RQ5: How Do TUI Symptoms and Root Causes Shape Repair Difficulty?}
\label{sec:rq5}

We condition repair outcomes on the symptom and root-cause taxonomies from Section~\ref{sec:taxonomy-study}, pooling all 24 attempts of every instance across the eight configurations rather than using a single configuration.
Because categories spread unevenly across repositories, Table~\ref{tab:taxonomy-evaluation} also lists rates without DeepSeek-Reasonix and Neovim and per-repository means; categories with $n<5$ are discussed only in descriptive terms.

\begin{table}[t]
\centering
\caption{Top-level taxonomy-conditioned resolved rates (\%).}
\label{tab:taxonomy-evaluation}
\scriptsize
\setlength{\tabcolsep}{3pt}
\begin{tabular*}{\columnwidth}{@{\extracolsep{\fill}}lrrrr@{}}
\toprule
\textbf{Category} & \textbf{$n$} & \textbf{Pooled} & \textbf{w/o R\&N} & \textbf{Repo-macro} \\
\midrule
\multicolumn{5}{@{}l}{\textbf{Symptom categories}} \\
Rendering Failures & \nSymDomRenderingFailures & \rSymDomRenderingFailures & \rxSymDomRenderingFailures (\nxSymDomRenderingFailures) & \rmSymDomRenderingFailures \\
Interaction Failures & \nSymDomInteractionFailures & \rSymDomInteractionFailures & \rxSymDomInteractionFailures (\nxSymDomInteractionFailures) & \rmSymDomInteractionFailures \\
State Display Failures & \nSymDomStateDisplayFailures & \rSymDomStateDisplayFailures & \rxSymDomStateDisplayFailures (\nxSymDomStateDisplayFailures) & \rmSymDomStateDisplayFailures \\
Process Failures & \nSymDomProcessFailures & \rSymDomProcessFailures & \rxSymDomProcessFailures (\nxSymDomProcessFailures) & \rmSymDomProcessFailures \\
\addlinespace
\multicolumn{5}{@{}l}{\textbf{Root-cause categories}} \\
Interaction \& State & \nRootDomInteractionStateFaults & \rRootDomInteractionStateFaults & \rxRootDomInteractionStateFaults (\nxRootDomInteractionStateFaults) & \rmRootDomInteractionStateFaults \\
Rendering \& Layout & \nRootDomRenderingLayoutFaults & \rRootDomRenderingLayoutFaults & \rxRootDomRenderingLayoutFaults (\nxRootDomRenderingLayoutFaults) & \rmRootDomRenderingLayoutFaults \\
Protocol \& Encoding & \nRootDomProtocolEncodingFaults & \rRootDomProtocolEncodingFaults & \rxRootDomProtocolEncodingFaults (\nxRootDomProtocolEncodingFaults) & \rmRootDomProtocolEncodingFaults \\
Terminal \& Session & \nRootDomTerminalSessionFaults & \rRootDomTerminalSessionFaults & \rxRootDomTerminalSessionFaults (\nxRootDomTerminalSessionFaults) & \rmRootDomTerminalSessionFaults \\
\bottomrule
\end{tabular*}
\end{table}

At the top level (Table~\ref{tab:taxonomy-evaluation}), Interaction Failures are repaired most often (\rSymDomInteractionFailures\%) and State Display Failures least often (\rSymDomStateDisplayFailures\%).
The latter gap is driven by DeepSeek-Reasonix.
Without the two largest repositories, State Display Failures reach \rxSymDomStateDisplayFailures\%, though on only \nxSymDomStateDisplayFailures instances.
Among root causes, Rendering \& Layout Faults are the hardest and stay hard under every view: \rRootDomRenderingLayoutFaults\% pooled and \rxRootDomRenderingLayoutFaults\% without the two repositories.
Interaction \& State Faults become easier without them, rising from \rRootDomInteractionStateFaults\% to \rxRootDomInteractionStateFaults\% when pooled.

\begin{figure}[t]
\centering
\includegraphics[width=\columnwidth]{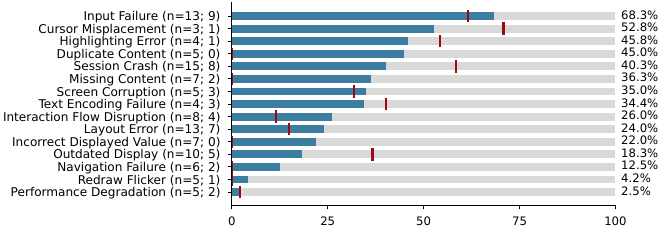}\\[1pt]
\includegraphics[width=\columnwidth]{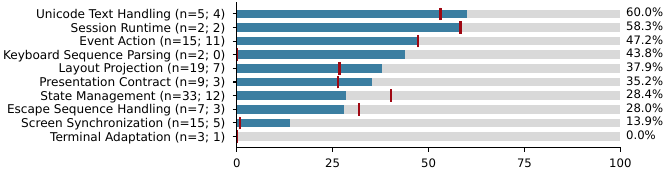}
\caption{Leaf-level resolved rates. Red ticks indicate rates without DeepSeek-Reasonix and Neovim; $n$ gives the total instances, followed by the count remaining without DeepSeek-Reasonix and Neovim (R\&N).}
\label{fig:rq5-leaf-difficulty}
\end{figure}

Figure~\ref{fig:rq5-leaf-difficulty} reports every leaf with its instance count.
The clearest pattern is in the root causes.
Screen Synchronization Faults are repaired least often among root-cause leaves, at \rRootScreenSynchronizationFault\% with $n=\nRootScreenSynchronizationFault$.
Once the two largest repositories are left out, the rate drops to \rxRootScreenSynchronizationFault\% with $n=\nxRootScreenSynchronizationFault$.
Their typical symptoms, Redraw Flicker (\rSymRedrawFlicker\%) and Performance Degradation (\rSymPerformanceDegradation\%), are the hardest symptom leaves.
The more repairable leaves tend to expose relatively local evidence at an input path or a text boundary.
These include Input Failure (\rSymInputFailure\%), Event Action Fault (\rRootEventActionFault\%), and Unicode Text Handling Fault, at \rRootUnicodeTextHandlingFault\% with $n=\nRootUnicodeTextHandlingFault$.
The same symptom can be easy or hard depending on its root cause, although the cells are small.
Interaction Failures from Interaction \& State Faults are resolved in \CellInterIS\% of attempts, versus \CellInterRL\% and \CellInterTS\% for Rendering \& Layout or Terminal \& Session Faults ($n=3$ instances each).

\rqfinding{5}{Visible symptoms alone do not determine TUI repair difficulty.
Agents handle local repair evidence more successfully, but struggle with temporal and environment-dependent mechanisms such as state propagation, screen synchronization, and terminal/session assumptions.}

\subsection{\texorpdfstring{RQ6: Why Do Agents Fail?}{RQ6: Why Do Agents Fail?}}
\label{sec:rq6}

\begin{table}[t]
\centering
\caption{Primary failure modes and behavior of coded trajectories (\%).}
\label{tab:failure-modes}
\scriptsize
\setlength{\tabcolsep}{3pt}
\begin{tabular*}{\columnwidth}{@{\extracolsep{\fill}}lr@{}}
\toprule
\textbf{Primary failure mode (unresolved)} & \textbf{Count (\%)} \\
\midrule
\textit{Symptom instead of fault} & 33 (34.4\%) \\
\quad Repair mechanism & 20 (20.8\%) \\
\quad Fault localization & 13 (13.5\%) \\
\textit{Incomplete or wrong target} & 26 (27.1\%) \\
\quad Incomplete requirement coverage & 18 (18.8\%) \\
\quad Issue understanding & 8 (8.3\%) \\
\textit{Validation and regression} & 19 (19.8\%) \\
\quad Validation & 12 (12.5\%) \\
\quad Regression introduced & 7 (7.3\%) \\
Budget exhausted & 18 (18.8\%) \\

\midrule
\textbf{Behavior} & \textbf{Unres. / Res.} \\
\midrule
Reproduced before editing in a terminal & \FmReproTermUn{} / \FmReproTermRe \\
Reproduced with a rendered-output test & \FmReproRenderUn{} / \FmReproRenderRe \\
No reproduction before editing & \FmReproNoneUn{} / \FmReproNoneRe \\
No validation after the last edit & \FmValNoneUn{} / \FmValNoneRe \\
Intended behavior inferred correctly & \FmExpCorrectUn{} / \FmExpCorrectRe \\
Intended behavior inferred partly & \FmExpPartialUn{} / \FmExpPartialRe \\
\bottomrule
\end{tabular*}
\end{table}

\begin{table}[t]
\centering
\caption{Resolved rate (\%) over all 24 attempts, by how completely the issue states each kind of information (number of issues in parentheses).}
\label{tab:issue-spec}
\scriptsize
\setlength{\tabcolsep}{3pt}
\begin{tabular*}{\columnwidth}{@{\extracolsep{\fill}}lrrr@{}}
\toprule
\textbf{Information in the issue} & \textbf{Fully stated} & \textbf{Partly stated} & \textbf{Not stated} \\
\midrule
Reproduction steps & 37.2 (67) & 24.3 (35) & 31.2 (8) \\
Expected behavior & 38.0 (84) & 16.9 (23) & 2.8 (3) \\
Acceptance criteria & 39.9 (64) & 27.6 (32) & 11.0 (14) \\
Visual evidence & 36.6 (47) & 0.0 (1) & 30.2 (62) \\
Error message & 36.4 (15) & 66.7 (3) & 30.9 (92) \\
Names code location & 43.0 (41) & 31.1 (17) & 25.0 (52) \\

\bottomrule
\end{tabular*}
\end{table}

\textbf{Trajectory analysis.}
We coded \FmTotal trajectories on \FmInstances instances from all 11 repositories: from the first run of each configuration, 12 unresolved attempts spread evenly over the four symptom domains and 3 resolved ones.
We coded each packet with LLM assistance and manual review using a codebook derived from open coding of 24 pilot trajectories.
We recorded its primary failure mode, strongest checks before and after editing, and whether its target matched the golden fix (Table~\ref{tab:failure-modes}).
A packet contains the issue, the golden patch, the F2P tests, the verification outcome, the agent's final patch, and every model call.
First, because a TUI separates what the screen shows from where the fault lies, \FmGLocate\% of coded failures address the symptom rather than the fault.
Of the failures, \FmPFaultLocalizationFailure\% edit a component that cannot enforce the failing invariant, and \FmPRepairMechanismFailure\% find the right component but apply a workaround such as a late clip or a null guard.
The fault sits in rendering and layout code in \FmLocRL of these \FmLocN failures, in interaction and state code in \FmLocIS, and in protocol and encoding code in the remaining one.
Second, in \FmExpPartialUn\% of the unresolved attempts, the change the agent was aiming for covered only part of the developer fix, and in \FmExpCorrectUn\% it covered the same behavior.
How completely an issue states that behavior is associated with the outcome, but it does not account for the failures (Table~\ref{tab:issue-spec}).
The two taxonomy coders rated each issue for this information with a rubric in the codebook.
Issues that state expected behavior or acceptance criteria fully are resolved more often than the others.
For expected behavior, this holds within DeepSeek-Reasonix, at \SpecExpYesReasonix\% vs.\ \SpecExpNotYesReasonix\%, and within Neovim, at \SpecExpYesNeovim\% vs.\ \SpecExpNotYesNeovim\%.
Reproduction steps show no such pattern.
Fully stated issues still fail often: of the \FmSpecYesN coded unresolved attempts on issues that state the expected behavior fully, \FmSpecYesNotCorrect\% did not infer it correctly.
Third, \FmAnyReproUn\% of the unresolved attempts run some check before editing, but only \FmReproTermUn\% reproduce the failure in a terminal, and \FmReproRenderUn\% only through a rendered-output test; among resolved attempts, 1 of \FmResolved reproduces the failure inside a live terminal.

\textbf{Contrasting trajectories.}
Two cases show how terminal and session behavior decides the outcome.
In \textit{agent-deck}~\cite{agent_deck_issue_579} (\CaseDeckFive of 24 resolved), an unresolved attempt read a background spill as an unclosed SGR style and appended resets, and its tests used strings without the \texttt{CSI K} erase sequences that actually paint past the pane.
For the \textit{gemini-cli} crash ``Cannot resize a pty that has already exited''~\cite{gemini_cli_issue_10258} (\CaseGemini of 24), a resolved attempt injected a fake PTY whose resize throws and extended the existing guard.
An unresolved attempt swallowed every resize error and broke a P2P test that requires other errors to be re-thrown.
Over all attempts, \PPtwoPRejected\% of patches passing every F2P test fail at least one hidden P2P regression test.

\textbf{Case studies.}
\label{sec:case-study}
One case illustrates each observation.

\begin{figure}[tbp]
\centering
\includegraphics[width=\columnwidth]{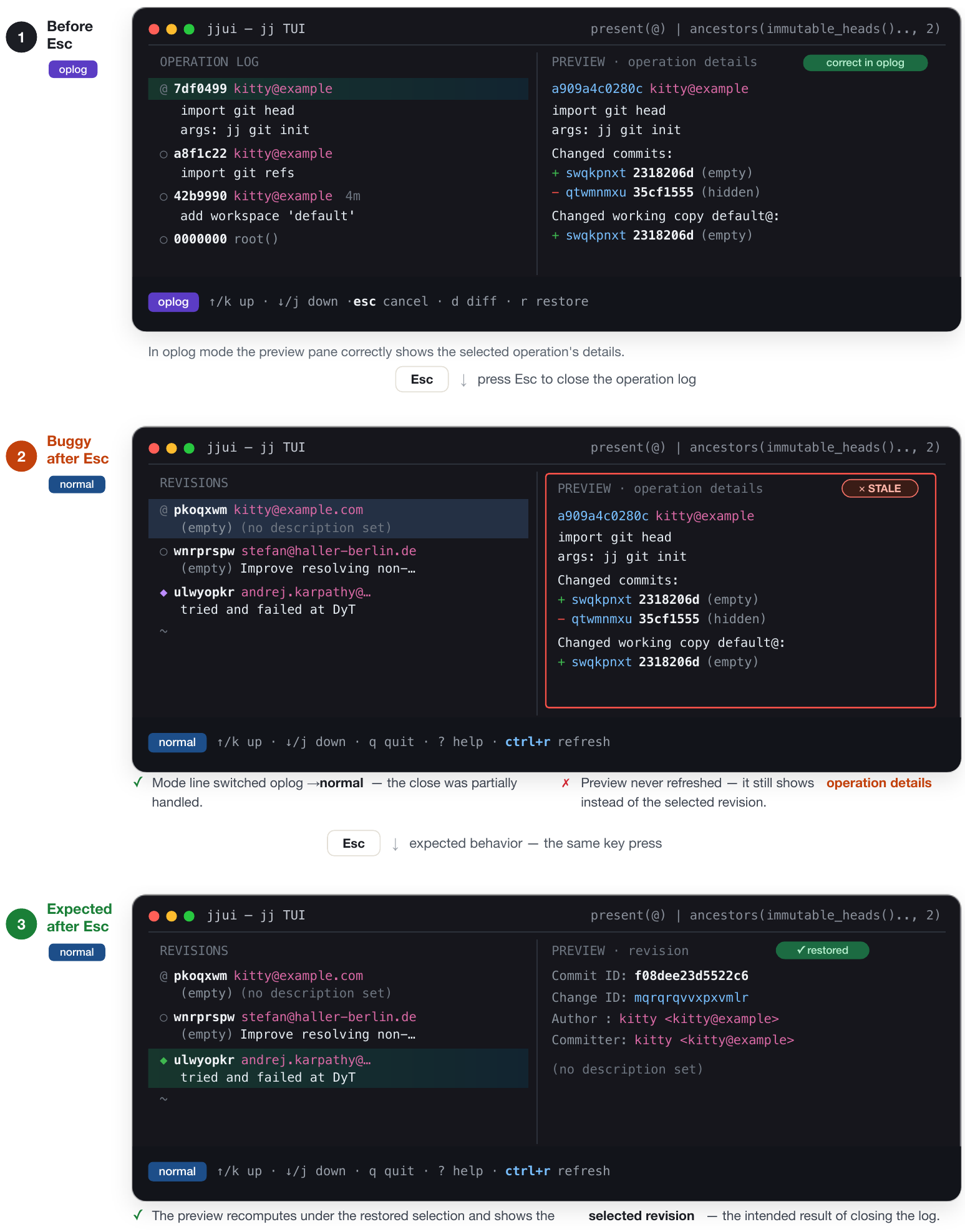}
\caption{Screen-level reproduction of the \textit{jjui} operation-log preview case~\cite{jjui_issue_430}.}
\label{fig:jjui-case-reproduction}
\end{figure}

\textit{A patch where the screen shows the symptom: jjui operation log.}
In \textit{jjui}~\cite{jjui_issue_430} (\CaseJjui of 24, Fig.~\ref{fig:jjui-case-reproduction}),
after \textit{Esc}, the mode line returns to normal, indicating that the operation-log view has been closed.
However, the preview pane does not refresh.
The golden patch makes the log model's cancel case also emit refresh and selection messages, which the F2P test checks.
Both coded attempts understood the symptom and inferred the intended behavior, but patched the application-level close handler instead.
One checked its patch on the preview's rendered view, which passed, whereas the hidden test checks the log component's own output.
The stale preview invites a patch where the screen shows it, but the repair belongs in the operation log's cancel handler, which must also send the refresh and selection updates downstream to views.

\textit{A frame read as correct: DeepSeek-Reasonix.}
In \textit{DeepSeek-Reasonix}~\cite{deepseek_reasonix_issue_1441} (\CasePlan of 24), later plan steps stay at ``$\circ$'' after \texttt{mark\_step\_complete}, and the golden patch makes the TUI reducer advance the running step.
One coded attempt rendered the panel, saw the unmarked steps, read them as working, and edited the desktop and dashboard reducers instead; the other blamed the web-dashboard bridge and ran out of budget.
Neither aimed at what the issue asks for.

\textit{A check that never draws the fault: jjui CJK text.}
In another \textit{jjui} issue~\cite{jjui_issue_526} (\CaseJjuiCjk of 24), the highlight pass mishandles the continuation cell of a wide character, so Chinese descriptions cannot be displayed normally.
Both coded attempts tested with screen-buffer renders that showed the CJK text correctly, and at least one never drew a highlighted row with an existing background.
Both then pursued truncation and parsing code: one ran out of iterations without a source edit, and the other submitted a patch that the hidden test rejected.

\rqfinding{6}{Most coded failures repair the symptom that the screen shows rather than the fault in the rendering pipeline or the state behind it, or aim at an incomplete or wrong target.
Agents rarely observe the terminal, so buffer and mocked-output checks can pass while the fault remains.}

\section{\texorpdfstring{Discussion}{Discussion}}
\label{sec:discussion}

\textbf{For agent and tool builders.}
Existing agent systems struggle with stateful, terminal-mediated TUI failures: they rarely observe the running TUI, and buffer- or mock-based reproductions often miss the fault (Section~\ref{sec:rq6}).
Both scaffolds expose a shell but no TUI driver; adding a pseudoterminal with a headless emulator would let agents replay keys, resize, and inspect the screen like the stronger verifiers (Table~\ref{tab:oracle}).
Yet screen observation alone did not improve resolved rates (Section~\ref{sec:rq4}): the gap is reconstructing the state, event, and terminal assumptions behind a wrong frame.
Tools tracing a screen region back to its underlying component and state would help agents move from symptom to fault.

\textbf{For benchmark and verifier design.}
Most TUIBench verifiers check the UI model or rendered frame; only \OraMechPty F2P tests drive a PTY.
Replaying interactions inside a terminal emulator and asserting on the screen tests user-visible behavior regardless of internal test structure.
Verifiers should also vary terminal conditions: Terminal \& Session and Protocol \& Encoding Faults depend on the emulator, key encoding, or size, yet only \OraTerminalEnvInst instances set terminal environment variables and \OraTerminalSizeInst fix or vary size.
Regression suites remain essential: P2P tests rejected \PPtwoPRejected\% of patches passing all F2P tests.

\textbf{For TUI developers.}
Executable TUI issues are scarce: \NPilotNone of \NCandRepos pilot repositories yielded no validated instance.
Exposing existing in-memory renderers, synthetic events, or headless emulators as a harness, and requesting the terminal emulator, \texttt{TERM}, and window size in issue templates, would ease reproduction for maintainers and agents alike.

\section{\texorpdfstring{Related Work}{Related Work}}
\label{sec:related}

\textbf{Issue-resolution benchmarks and SE agents.}
TUIBench reuses the SWE-bench recipe~\cite{swe_bench}: an issue-linked PR, golden and test patches, and hidden F2P/P2P tests in a container.
Multi-SWE-bench~\cite{multi_swe_bench} and SWE-Bench Pro~\cite{swe_bench_pro} extend it to more languages and longer headless tasks; SWE-bench Multimodal~\cite{swe_bench_multimodal}, the closest work, targets browser GUIs with screenshots.
General repair agents~\cite{swe_agent,openhands,autocoderover,Xia2025LiveSWEAgent} lack TUI-specific tools, trajectory studies~\cite{Bouzenia2025TARTrajectories,majgaonkar2025trajectories} and SWT-Bench~\cite{swt_bench} analyze agent actions and test generation, and SWE-bench failure studies highlight wrong localization, symptom-masking repairs, and weak visual verification~\cite{liu2025issuefailures}.

\textbf{Terminal agents and AI coding tools.}
InterCode~\cite{intercode}, Terminal-Bench~\cite{terminal_bench}, and LongCLI-Bench~\cite{longcli_bench} evaluate agents that \emph{use} a shell, and design studies view the terminal as a human--agent medium~\cite{terminal_is_all_you_need}; in TUIBench the terminal application itself is repaired.
Recent work models AI coding tools as layered systems spanning interaction, context, reasoning, orchestration, execution, and state management~\cite{ai_coding_tool_pitfalls}.

\textbf{TUI testing and terminal emulation.}
Framework harnesses replay events and assert on rendered output~\cite{teatest,textual_snapshot,ratatui_testbackend,ink_testing_library}, while emulator and PTY libraries~\cite{pyte,pexpect} drive programs and read back screens.
These underlie the oracle classes in Table~\ref{tab:oracle}.

\textbf{GUI defects and repair.}
GUI studies classify defects~\cite{gui_defects,gui_characterization}, detect visual issues~\cite{owl_eyes}, reproduce crashes~\cite{recdroid}, and repair web layouts via CSS search~\cite{xfix,mfix,ifix}.
These rely on widget trees, DOM, or pixels absent in TUIs, where repair reconciles interactive state with the terminal grid.

\section{Threats to Validity}
\label{sec:threats}

\textbf{Selection.} TUIBench covers 11 actively maintained, test-backed open-source projects spanning classic terminal tools and AI-agent TUIs, required for reproducible hidden-test evaluation.
Results may not generalize to private, inactive, less-tested, or other-framework projects; we mitigate this via three candidate batches (including a systematic GitHub query), released selection rules, rejected-candidate comparison, plus leave-out and macro-averaged resolved rates across projects.

\textbf{Evaluation construct.} Verifiers check the UI model and rendered frame rather than a live terminal.
We audited all \NFtwoPTests F2P tests (Section~\ref{sec:oracles}), removed flaky tests across three rounds, and guard regressions with P2P suites.

\textbf{Labeling and stochasticity.} Two coders independently applied the codebook and adjudicated disagreements; on held-out issues, $\kappa={}$\KappaSymLeaf for symptoms and \KappaRootLeaf for root causes.
Their ratings read discussions unseen by agents; one author coded RQ6 with LLM help.
Paired tests span three runs.

\section{Conclusion}

We introduced TUIBench, a benchmark for TUI issue resolution built with the SWE-bench recipe and fully released curation.
It packages 110 issues from 11 maintained, test-backed projects as executable instances for reproducible evaluation and analysis of terminal-based interactive software.
Most verifiers check UI-level behavior via renderers and emulators rather than a live terminal, and independent coders apply the taxonomy consistently.
Across three runs of eight configurations, the best resolves \BestRate\% of instances and \NNever are never resolved.
In a coded sample, many failures address the symptom or aim at an incomplete or wrong target, and agents rarely observe the running TUI.
We hope TUIBench drives better terminal reproduction and verification.

\section{Data Availability Statement}
\label{sec:data}

The TUIBench GitHub repository is publicly available at \url{https://github.com/pippaye/tui-bench}.
It provides \NInstances main instances and \NExt extension instances, Dockerfiles, the taxonomy codebook and adjudicated labels, evaluation harnesses for mini-SWE-agent and OpenHands, and result tables.
\href{https://github.com/pippaye/tui-bench/releases/tag/v1.0.0}{Release v1.0.0} provides raw agent trajectories and verification logs for all \NAttempts attempts.

\bibliographystyle{IEEEtran}
\bibliography{references}

\end{document}